\documentclass[11pt]{article}
\usepackage[a4paper,margin=1in]{geometry}
\usepackage{amsmath,amssymb,amsfonts,amsthm,booktabs,graphicx}
\usepackage{placeins}
\usepackage[numbers]{natbib}
\usepackage{hyperref,xcolor,array,tikz}
\providecommand{\doi}[1]{\href{https://doi.org/#1}{\nolinkurl{doi:#1}}}
\usetikzlibrary{arrows.meta,positioning}

\hypersetup{colorlinks=true,linkcolor=blue!55!black,citecolor=blue!55!black,urlcolor=blue!55!black}
\newcommand{\Tr}{\operatorname{Tr}}
\newcommand{\vecop}{\operatorname{vec}}
\newcommand{\sigmoid}{\operatorname{sigmoid}}
\newtheorem{proposition}{Proposition}
\title{\textbf{PSQR: Geometry-Aligned Few-Qubit Learning\\
for Local Positive-Semidefinite Descriptors}}
\author{Xiao-Ke Wang, Bo-Yan Zhang, Ruoting Dou, Han Jia\\[0.5em]
\small National Laboratory of Solid State Microstructures and School of Physics,\\
\small Collaborative Innovation Center of Advanced Microstructures,\\
\small Nanjing University, Nanjing 210093, China}
\date{}
\hypersetup{pdftitle={PSQR: Geometry-Aligned Few-Qubit Learning for Local Positive-Semidefinite Descriptors},pdfauthor={Xiao-Ke Wang, Bo-Yan Zhang, Ruoting Dou, Han Jia}}
\begin{document}
\maketitle

\begin{abstract}
Visual trackers rely on repeatable landmarks that remain identifiable across camera motion. While a true corner produces strong image gradients along two distinct directions, sensor noise on a flat surface can exhibit the same directional balance at much lower amplitude. We introduce a hybrid classifier that scores corners and junctions on two qubits from a classically computed $2\times2$ structure tensor, without loading pixels into a quantum register. Its positive-semidefinite-to-Schmidt quantum representation (PSQR) maps relative principal gradient energies to Schmidt probabilities: directional balance equals squared concurrence. Each layer re-uploads total gradient energy and directional balance to distinguish strong junctions from weak noise. Spectral PSQR suffices for rotation-invariant tasks such as corner scoring and point-cloud dimensionality; when orientation or channel identity carries the label, full PSQR preserves the eigenbasis through canonical purification. On 15,000 held-out patches from 600 images, Schmidt-QPP had the highest mean F1 among five 25-parameter two-qubit architectures. Under Gaussian noise, it outperformed FAST and logistic regression in full-image spatial F1. The frozen classifier compiled to two CZ gates at depth six. Each of two superconducting processors matched the noiseless simulation on all 20 patch classifications, with a mean absolute probability error of about 0.011.
\end{abstract}
\noindent\textbf{Keywords:} quantum machine learning, Schmidt encoding, positive-semidefinite descriptors, structure tensor, quantum readout, quantum hardware

\section{Introduction}
A mobile robot estimating its pose and an augmented-reality headset keeping a virtual object
registered to a room face the same correspondence problem: which image points can be
reliably re-identified as the camera moves? Feature-based simultaneous localization and
mapping (SLAM) systems such as ORB-SLAM3 rely on these correspondences to constrain camera
motion~\cite{campos2021orbslam3}. A point on a straight edge is inherently ambiguous because
displacing it along the edge leaves its local appearance unchanged. A corner or junction, by
contrast, provides intensity variation along two distinct directions---the geometric basis
for selecting trackable windows from the local gradient tensor~\cite{shi1994good}. In
low light, longer exposures can blur genuine gradients even under slow camera motion~\cite{liu2021mbavo}, whereas noise on a nearly flat surface can produce
two-directional variation where no real landmark exists.

Classical approaches to keypoint detection range in complexity from hand-crafted tests to learned image models.
Hand-crafted detectors such as Harris combine the two principal gradient energies into a
fixed analytical response~\cite{harris1988combined}, while FAST tests local intensity
patterns around a candidate and ORB pairs oriented FAST keypoints with binary descriptors
for efficient matching~\cite{rosten2006machine,rublee2011orb}. Learned front-ends take a
different approach: SuperPoint jointly predicts keypoint locations and descriptors from a
full image~\cite{detone2018superpoint}, and lightweight architectures such as XFeat restrict
convolutional width to remain practical on resource-limited hardware~\cite{potje2024xfeat}.
Because these systems already run effectively on classical hardware, we focus on
representation: given a candidate window, what geometric information must enter a
few-qubit circuit for it to distinguish a true corner from an edge or a noisy background?

Several quantum vision proposals place the boundary with classical processing at the pixel
level. Hybrid quantum edge detectors evaluate pixel-patch responses against a
mask~\cite{geng2022hybrid}, whereas quantum fast corner detection compares a central pixel with its
neighbors and thresholds the count~\cite{yuan2023quantumfast}. Quantum gradient methods
encode the image itself to compute finite differences for a Harris-style
detector~\cite{sohail2026gradients}. PSQR places no pixels in a quantum register.
Instead, a classical processor summarizes each window's gradients in a $2\times2$
positive-semidefinite (PSD) structure tensor, and two qubits encode its normalized spectrum.
For nonzero energy, the Harris factorization separates gradient strength from directional
balance, which the prepared state encodes in its concurrence (Equation~\eqref{eq:harris}).
The circuit learns its own corner score from these two cues.

\begin{figure}[tb]
\centering
\includegraphics[width=\linewidth]{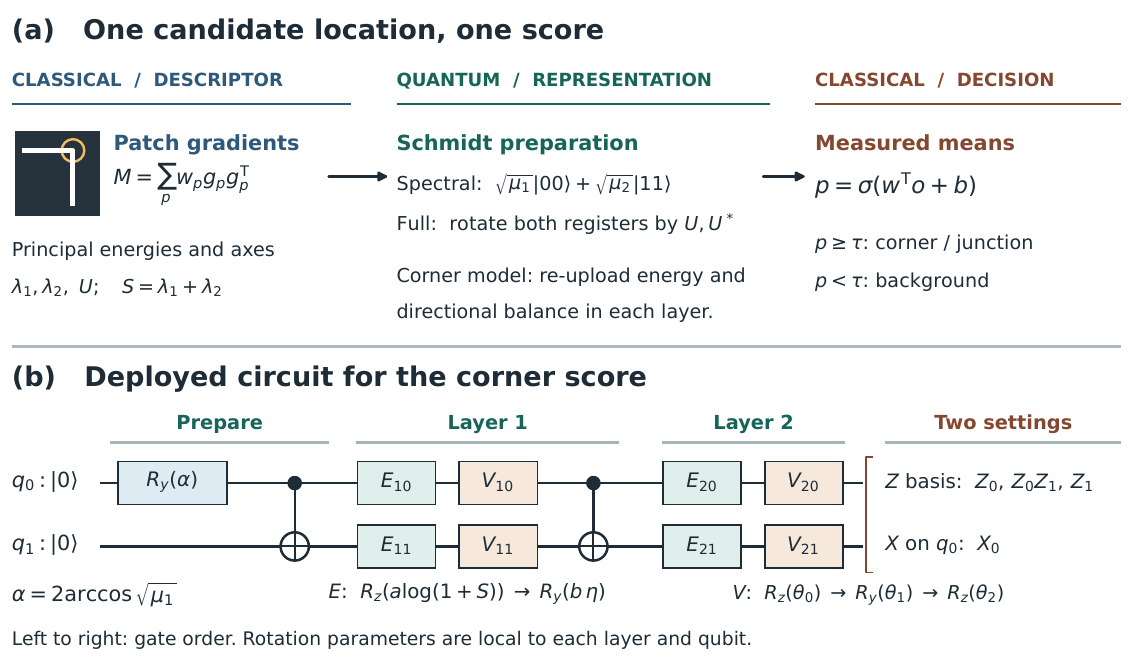}
\caption{PSQR classifier architecture and logical circuit. (a) A classical processor
forms a tensor at a candidate (illustrated). Its normalized eigenvalues
$\mu_i$ set the Schmidt amplitudes; full PSQR also uses the eigenbasis $U$.
The corner branch re-uploads total energy $S$ and directional balance $\eta$.
(b) The deployed spectral branch has two qubits and two layers. The filled
control and circled target denote CNOT. In separate executions the same
output state is measured in the joint $Z$ basis or in $X$ on qubit 0.
The four means enter a classical sigmoid head. We train the rotations and
head by statevector simulation and choose the decision threshold on validation data.}
\label{fig:pipeline}
\end{figure}

In Figure~\ref{fig:pipeline}, PSQR maps the normalized principal gradient energies to the
Schmidt probabilities of a two-qubit state. For nonzero energy, an ideal rank-one edge
maps to a separable product state, whereas
two equally strong principal directions yield a maximally entangled state. However, trace
normalization assigns the same spectrum to both a strong junction and a weak noisy patch
whenever their directional balance matches. Each trainable layer therefore re-uploads both
the log-transformed total energy $\log(1+S)$ and the directional balance $\eta$, retaining
signal amplitude alongside the normalized geometry. Rotating a
corner leaves its normalized spectrum unchanged; when a task instead depends on orientation
itself, full PSQR preserves the eigenbasis through canonical
purification~\cite{DuttaFaulkner2021}.

On 15,000 held-out patches, Schmidt-QPP led five 25-parameter two-qubit classifiers
in mean F1. Re-uploading energy preserves corner--background contrast lost to normalization.
In full images under Gaussian noise, Schmidt-QPP achieved higher spatial F1 than FAST
and logistic regression. A matched product-state control tests the initial preparation.
Spectral PSQR performed better on point-cloud dimensionality; full PSQR performed better
on tensor orientation and channel coupling measured by cross-spectral density or coherence.
Absorbing the final CNOT into the Pauli readout left two CZ gates at depth six.
Both superconducting processors matched the noiseless classification of all 20 patches.

\section{From Local Geometry to Quantum States}
\label{sec:representation}
Let $A(x)\in\mathbb{C}^{d\times d}$ be a nonzero Hermitian positive-semidefinite (PSD)
descriptor of a local observation $x$, paired with a binary or multiclass target defined by
the downstream task. Write
\begin{equation}
S=\Tr A,\qquad \rho_A=A/S
=U\operatorname{diag}(\mu_1,\ldots,\mu_d)U^\dagger,
\quad \mu_1\ge\cdots\ge\mu_d\ge0.
\label{eq:normalization}
\end{equation}
The normalized eigenvalues sum to one. Using the vectorization convention
$\vecop(X)=\sum_{ij}X_{ij}|i\rangle|j\rangle$, we define two quantum encodings:
\begin{equation}
|\Psi_A^{\rm spec}\rangle=\sum_i\sqrt{\mu_i}|ii\rangle,
\qquad
|\Psi_A^{\rm full}\rangle=\vecop(\sqrt{\rho_A})
=(U\otimes U^*)|\Psi_A^{\rm spec}\rangle.
\label{eq:psqr}
\end{equation}
Both encodings act on two registers of $\lceil\log_2 d\rceil$ qubits, using zero padding
when $d$ is not a power of two. Full PSQR recovers the normalized operator $\rho_A$ as the
reduced state of the first register, discarding only the positive scale factor: $A$ and $cA$ ($c>0$) map to the same state, and retaining the trace $S$ restores
$A=S\rho_A$. Spectral PSQR further discards the eigenbasis. Consequently, under a unitary
change of basis $A\mapsto QAQ^\dagger$, full PSQR transforms covariantly via $Q\otimes Q^*$,
whereas spectral PSQR remains invariant.

\subsection{Corner geometry in two qubits}
For an image patch with gradients $g_p=(I_x(p),I_y(p))^\mathsf T$ and nonnegative spatial
weights $w_p$, define the local structure tensor as
\begin{equation}
M=\sum_p w_pg_pg_p^\mathsf T,
\qquad S=\lambda_1+\lambda_2>0,
\qquad \eta=\frac{4\lambda_1\lambda_2}{S^2}.
\label{eq:tensor}
\end{equation}
Here $\lambda_1\ge\lambda_2\ge0$ are the tensor eigenvalues, $S$ is the total weighted
gradient energy, and $\eta$ quantifies how evenly that energy is distributed across the two
principal directions. Under the ideal spectral encoding for $S>0$, state preparation yields
\begin{equation}
|\psi_M\rangle=\sqrt{\lambda_1/S}|00\rangle
+\sqrt{\lambda_2/S}|11\rangle,
\qquad C^2=4\lambda_1\lambda_2/S^2=\eta,
\label{eq:concurrence}
\end{equation}
where $C$ is the pure-state concurrence~\cite{Wootters1998}. In this ideal mapping, the
tensor rank---the dimension of the weighted gradient span---becomes the Schmidt rank of
$|\psi_M\rangle$: an ideal rank-one edge maps to a separable product state ($C=0$), whereas
equal principal energies yield a maximally entangled Bell state ($C=1$). The
classical Harris corner response factorizes in terms of total energy and
concurrence:
\begin{equation}
R_H=\det M-k(\Tr M)^2=S^2(C^2/4-k).
\label{eq:harris}
\end{equation}
Thus $C^2>4k$ determines whether the response is positive, while $S^2$ sets its magnitude at
a fixed directional balance. A strong edge can therefore carry large $S$ with small $C^2$.
Patches with zero gradient energy are handled via an explicit numerical convention rather
than trace normalization.

The Pauli expectations of $|\psi_M\rangle$ give the difference in spectral weights and the concurrence: $\langle
Z_0\rangle=\langle Z_1\rangle=\mu_1-\mu_2$, $\langle XX\rangle=C$, $\langle YY\rangle=-C$,
and $\langle ZZ\rangle=1$. These identities motivate using both local and two-qubit
correlation readouts. For known eigenvalues, these quantities are classically computable.
The learning and hardware experiments evaluate the trained circuit that follows state preparation.

\subsection{Choosing what to retain}
\begin{proposition}[Encoding rule]
\label{prop:rule}
Let $f$ be a deterministic target on nonzero Hermitian PSD matrices. If $f(cA)=f(A)$ for
every $c>0$ and $f(QAQ^\dagger)=f(A)$ for every unitary $Q$, then $f(A)=g(\mu(A))$ for some
function $g$ of the ordered normalized spectrum. If two normalized isospectral operators
carry different labels, no predictor receiving only spectral PSQR can distinguish them.
\end{proposition}
Positive-scale invariance allows us to restrict attention to the unit-trace slice $\Tr A=1$.
On this slice, two matrices share the same ordered spectrum if and only if they are
unitarily conjugate, so basis invariance forces them to share the same label. Conversely,
distinct labels along a single unitary orbit cannot be separated by a purely spectral
representation. When the predictor also receives the trace $S$, an energy-dependent target
need not be scale invariant.
Input covariance alone does not constrain the trainable layers~\cite{Nguyen2024EQNN}.

For noisy binary labels, suppose both predictors receive the same trace. Set $F=(S,\rho_A)$, $T=(S,\mu(A))$, and let $R(V)=\inf_h\mathbb E[(Y-h(V))^2]$ over all measurable predictors. Then
\begin{equation}
 R(T)-R(F)=\mathbb E\!\left[(\mathbb E[Y\mid F]-\mathbb E[Y\mid T])^2\right].
 \label{eq:basis-risk}
\end{equation}
Thus the basis strictly improves optimal squared-loss prediction exactly when the two conditional means differ with positive probability. This gives a task-level criterion, not a guarantee about the F1 of a fitted circuit. Appendix~S1 gives the derivation and the stability bound for the encoded state.

For example, $\operatorname{diag}(3/4,1/4)$ and its $90^\circ$ rotation share
the same spectral state, whereas full PSQR swaps their amplitudes so that the
probability of $|00\rangle$ changes from $3/4$ to $1/4$. The orientation test below examines
whether this distinction persists under entrywise perturbations.

\subsection{An orientation test of the encoding rule}
Does retaining principal-axis orientation improve classification under entrywise perturbations?
Does it matter when the label depends only on the spectrum? We generated 6000 synthetic
tensors by sampling the principal-axis angle independently of the eigenvalue pair. After
perturbing the entries, we projected the tensors back onto the PSD cone. From these same
noisy inputs we predicted either the original orientation class or an isotropy label.
The split contains 3600/1200/1200 training, validation, and test tensors. The sign of
$\cos(2\theta)$ for the clean principal-axis angle gives the orientation label; the dataset
median of the clean directional balance sets the isotropy cutoff. The spectral and full PSQR classifiers share the same
trainable block, while a raw-entry angle-encoded reference uses the same 25-parameter budget
with a different encoding and readout. On the orientation task,
full PSQR achieves 0.9757 accuracy versus 0.5072 for spectral PSQR (compared with 0.5067 for
always predicting the training-set majority class); on the rotation-invariant isotropy task,
their accuracies differ by less than 0.002 (Table~\ref{tab:orientation}). Full-matrix
logistic regression also reaches 0.9750 on orientation, which likewise reflects access to
basis information.

\begin{table}[t]
\centering
\caption{Accuracy on held-out noisy tensors (mean $\pm$ sample standard deviation across five training seeds).}
\label{tab:orientation}
\begin{tabular}{lrr}\toprule
Encoding & Orientation & Isotropy \\\midrule
Spectral PSQR & $0.5072\pm0.0008$ & $0.9362\pm0.0012$ \\
Full PSQR & $0.9757\pm0.0024$ & $0.9343\pm0.0008$ \\
Raw-entry angle QNN & $0.8800\pm0.0034$ & $0.8850\pm0.0276$ \\\bottomrule
\end{tabular}
\end{table}

\section{Few-Qubit Models}
\label{sec:models}
\subsection{Energy-aware Schmidt-QPP}
Our corner classifier adopts a data re-uploading
architecture~\cite{perezsalinas2020reuploading} with phase rotations motivated by quantum
phase processing (QPP)~\cite{wang2023qpp}. It prepares the spectral state in
Equation~\eqref{eq:concurrence} using $R_y(2\arccos\sqrt{\mu_1})$ on qubit 0 followed by
$\mathrm{CNOT}_{0\to1}$. For layer $\ell$ and qubit $q$, define
\begin{equation}
V_{\ell q}=R_z(\theta_{\ell q2})R_y(\theta_{\ell q1})R_z(\theta_{\ell q0}),
\quad E_{\ell q}=R_y(b_{\ell q}\eta)R_z(a_{\ell q}\log(1+S)).
\label{eq:gates}
\end{equation}
Matrix products act from right to left. Each trainable layer applies
\begin{equation}
U_\ell={\rm CNOT}_{0\to1}\bigotimes_{q=0}^1(V_{\ell q}E_{\ell q}),
\qquad p_\theta=\sigmoid(w^\mathsf To+b),
\label{eq:network}
\end{equation}
where $o=(\langle Z_0\rangle,\langle Z_1\rangle,\langle ZZ\rangle,\langle XX\rangle)$
contains the four expectation values. The sigmoid maps their affine combination to the
corner probability. With two layers, the model contains 12 variational angles, eight
encoding scales, and five head parameters, totaling 25 trainable parameters. The initial
Schmidt state encodes directional balance. Each layer re-uploads this balance together with
total energy so the classifier can distinguish weak, spectrally balanced noise from strong
corner structure. For $S\le10^{-8}$ we set the leading spectral weight to one and $\eta$
to zero before clipping the weight to $[10^{-6},1-10^{-6}]$. This numerical convention
approximates the ideal boundary states.

\paragraph{Compiling the final entangler into the readout.}
The nominal two-layer circuit contains three CNOTs: one for Schmidt preparation and one in
each trainable layer. Let $D$ denote the final CNOT (control 0, target 1); its conjugation
action on the Pauli readout observables is~\cite{aaronson2004stabilizer}
\begin{equation}
 D^\dagger (Z_0,Z_1,Z_0Z_1,X_0X_1)D
       =(Z_0,Z_0Z_1,Z_1,X_0).
\label{eq:terminal}
\end{equation}
For any state $\rho$ entering $D$, cyclicity of the trace yields $\Tr(D\rho D^\dagger
P)=\Tr(\rho D^\dagger P D)$ for each component $P$. A joint $Z$ measurement supplies the
first three expectations; a separate $X_0$ measurement supplies the fourth. The frozen
head therefore receives the same ideal inputs without the final CNOT. The preparation
CNOT and the first layer's CNOT remain.

\subsection{Full-operator and reference circuits}
For a real $2\times2$ operator with eigenbasis rotation $U(\varphi)$, full PSQR appends
$R_y(2\varphi)$ to each register after spectral preparation, requiring three $R_y$ gates and
one CNOT for state preparation. For $d=3,4$, our simulator prepares the corresponding
square-root amplitudes on four qubits and then applies the shared trainable block to that state.

The phase-coordinate reference starts in $|00\rangle$ and re-uploads
standardized tensor features as rotation angles instead of preparing Schmidt amplitudes.

\section{Evaluation}
\label{sec:evaluation}
We evaluate the learned binary corner classifiers on patches. We compute F1 at the threshold
selected on validation data and average precision (AP) as the noninterpolated area under the
precision--recall curve. For multiclass tasks we use macro-averaged scores. For training runs
repeated across seeds, we report the mean and sample standard deviation.

The binary image benchmark comprises synthetic L-corners, T-junctions, and X-junctions with
randomized position, rotation, width, contrast, and appearance. A split of 180/60/60 distinct images
yields 4500 training, 1500 validation, and 1500 test patches, with 20\% positives.
For patch-level noise tests, we corrupt the image before re-extracting local features at
fixed candidate centers. For full-image detection under Gaussian noise, we match detected
points to annotated corners by location (Section~\ref{sec:noise}).

\subsection{Corner learning and quantum-model comparisons}
Table~\ref{tab:family} compares five simulated two-qubit classifiers with two layers,
25 trainable parameters, and the same input eigenvalues. The reference circuits use eight
trainable coefficients for local input rotations, matching the eight re-uploading scales
in Schmidt-QPP. The candidate fourth observables were $XX$ and $YY$.
Schmidt-QPP had the highest mean F1 (0.9134), 0.0116 above the nearest baseline,
the separable circuit (paired 95\% bootstrap interval, 0.0053 to 0.0183).
Data re-uploading gave the highest AP (0.9344); Schmidt-QPP ranked second (0.9294).

The preparation ablation used the $XX$ readout and the original 60-image test set.
We removed only the preparation CNOT and retrained with identical initial weights and
batch ordering, keeping 25 parameters, two downstream CNOTs and the readout fixed.
The product-state control therefore still receives $\eta$ in each layer and can generate
entanglement after preparation.
Schmidt preparation gave 0.9279 F1 and 0.9539 AP, and product preparation gave 0.9300 F1
and 0.9479 AP, yielding Schmidt-minus-product
differences of $-0.0021$ in F1 and $+0.0059$ in AP. The paired 95\% image-bootstrap intervals were
$[-0.0056,0.0015]$ for F1 and $[-0.0024,0.0142]$ for AP, conditional on the same five training seeds.

On that same test set and the matched preparation coordinates, logistic regression gave 0.9246 F1 and 0.9652 AP. A 25-parameter multilayer perceptron (MLP) using the two Schmidt amplitudes, log energy and directional balance gave 0.9244 F1 and 0.9691 AP.
Both classical models reach similar F1 and higher AP than Schmidt-QPP. Their scores show
how well classical models can predict corners from these coordinates; the circuit comparison
asks how well a shallow quantum model can use the same information.

\begin{table}[t]
\centering
\caption{Five two-qubit, 25-parameter classifiers evaluated on 15,000 held-out patches
from 600 new images. Entries are means $\pm$ sample standard deviations over five shared
training seeds. Each model family used mean validation F1 to choose its fourth observable
and learning rate.}
\label{tab:family}
\begin{tabular}{lrr}\toprule
Model & F1 & AP \\\midrule
Energy-aware Schmidt-QPP & {\boldmath$0.9134\pm0.0019$} & $0.9294\pm0.0019$ \\
Separable VQC & $0.9019\pm0.0071$ & $0.9290\pm0.0073$ \\
Data re-uploading QNN & $0.9007\pm0.0115$ & {\boldmath$0.9344\pm0.0079$} \\
IQP-VQC & $0.8937\pm0.0155$ & $0.9245\pm0.0120$ \\
HEA-VQC & $0.8935\pm0.0148$ & $0.9264\pm0.0075$ \\\bottomrule
\end{tabular}
\end{table}

Harris, FAST, and
ORB~\cite{harris1988combined,rosten2006machine,rublee2011orb} are evaluated by spatial point
matching for F1 and candidate-response scoring for AP, whereas the learned classifiers score
fixed candidate patches.

\subsection{Energy retention and noise-aware training}
\label{sec:noise}
Weak background noise can produce gradients in two directions, just as a corner can.
In one realization of Gaussian noise at $\sigma=0.01$, background and keypoint patches
had similar median normalized eigenvalues $\mu_2$ (0.4215 and 0.3751), but their median
total energies were 0.0141 and 5.1422, respectively. At this noise level, the
pure-spectrum Schmidt QNN gave a mean F1 of 0.3586 across five training seeds and
three noise realizations. Re-uploading total energy in Equation~\eqref{eq:gates} retains the
contrast that trace normalization removes.

\begin{figure}[!htbp]
\centering
\includegraphics[width=\linewidth]{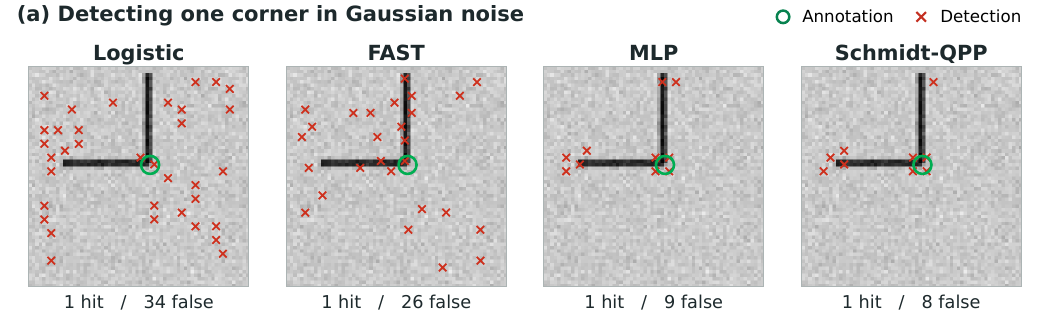}\par\smallskip
\includegraphics[width=\linewidth]{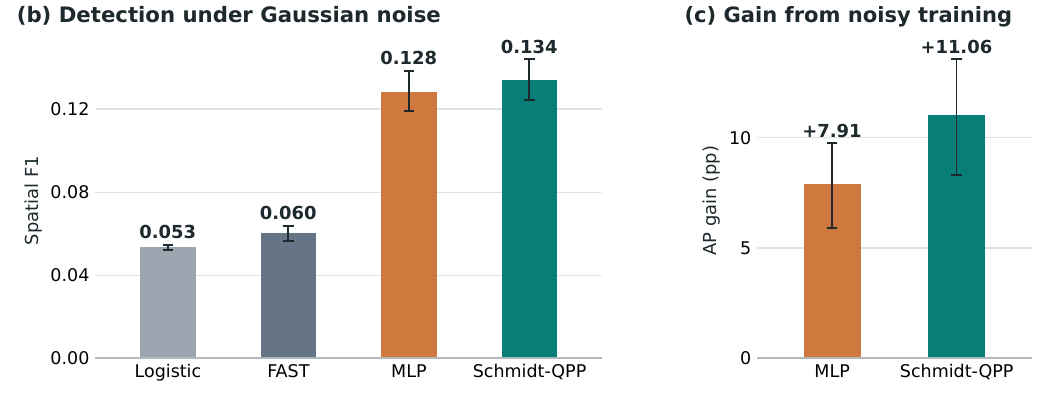}
\caption{Detecting corners in Gaussian noise and learning from impulse noise.
(a) An original held-out L corner (image 81) illustrating one fewer false
alarm for Schmidt-QPP than for the MLP at $\sigma=0.04$ on a $[0,1]$ intensity
scale. Crosses mark all returned points; the ring marks the annotation.
Each method can return up to 35 points. (b) Full-image spatial F1 at the
same noise level on 180 independent test images, using one-to-one matching within three
pixels and three noise draws. (c) Patch AP gain from mixed versus clean training
at 3\% impulse noise on 600 separate images. Both trainable networks have 25 parameters.
Whiskers are 95\% bootstrap intervals over images and, for the networks, five training seeds.}
\label{fig:noise}
\end{figure}

All four methods found the L corner in Figure~\ref{fig:noise}(a) at $\sigma=0.04$,
but Schmidt-QPP returned eight false positives, the MLP nine, FAST 26, and logistic
regression 34. Across 180 independent images at the same Gaussian noise level,
spatial F1 was 0.134 for Schmidt-QPP, 0.128 for the MLP, 0.060 for FAST and 0.053
for logistic regression (Figure~\ref{fig:noise}(b)). The Schmidt-QPP minus MLP
difference was 0.0058 (paired 95\% bootstrap interval, $-0.0020$ to 0.0138).

Replacing two thirds of the 4500 clean training patches with noisy versions improved
patch F1 under 3\% impulse noise by 4.78 percentage points for Schmidt-QPP and 2.70 for
the MLP. The paired 95\% interval for the difference in gains on this primary outcome
included zero. AP rose by 11.06 percentage points for Schmidt-QPP and 7.91 for the MLP
(Figure~\ref{fig:noise}(c)), a difference of 3.15 points (paired 95\% interval, 0.90 to
5.30). The MLP retained the higher final AP (0.7832 versus 0.6692).

\subsection{Basis information in point clouds and signals}
The point-cloud and four-channel signal benchmarks each use 75 independent groups per
class, four observations per group, and a group-disjoint 60/20/20 split. Both PSQR
branches use the same four-qubit, 47-parameter block and five training seeds.

In a 3D point cloud, rotating a neighborhood does not change its local dimensionality:
a linear, planar, or volumetric neighborhood retains its class. Spectral PSQR achieves
$0.8079\pm0.0113$ macro-F1 compared with $0.7640\pm0.0579$
for full PSQR, while logistic regression on the spectral coordinates reaches 0.8225. Here, retaining the eigenbasis introduces variation unrelated to
the target label.

For the signal task, the identity of the coupled channels helps distinguish the classes.
This four-channel benchmark classifies front-coupled, back-coupled, and diffuse lagged
patterns from covariance, 8--12 Hz cross-spectral density (CSD), and coherence matrices.
Switching from spectral to full PSQR increases mean macro-F1 from 0.3836 to 0.9855 on CSD and from
0.6922 to 0.9621 on coherence. With covariance as input, the scores barely differ (0.7087 versus 0.7054).
Logistic regression on the full matrices attains 1.0000 across all three descriptors,
indicating that channel identity is informative in these synthetic signals and is likewise
accessible to a classical learner.

\FloatBarrier
\section{Two-Qubit Inference on Hardware}
\label{sec:hardware}
We exported the trained Schmidt classifier with Qiskit~\cite{qiskit2024}. On 22--23 November 2026,
we evaluated it on the Baihua and Shenglian processors of the Quafu Superconducting Quantum
Computing platform~\cite{baqisQuafuSuperconducting}. The test panel, weights,
decision threshold, and readout protocol were fixed prior to replication. The panel consists
of one patch from each of 20 randomly selected test images, sampled without reference to
labels or scores; 11 of these patches have zero gradient energy. On both processors, each
inference circuit compiled to two CZ gates at depth six including measurement. We collected
4096 shots in each of two measurement settings per patch: a joint $Z$ readout for
$(Z_0,Z_0Z_1,Z_1)$ and an $X$ measurement on the control qubit for $X_0$.

\begin{figure}[t]
\centering
\includegraphics[width=\linewidth]{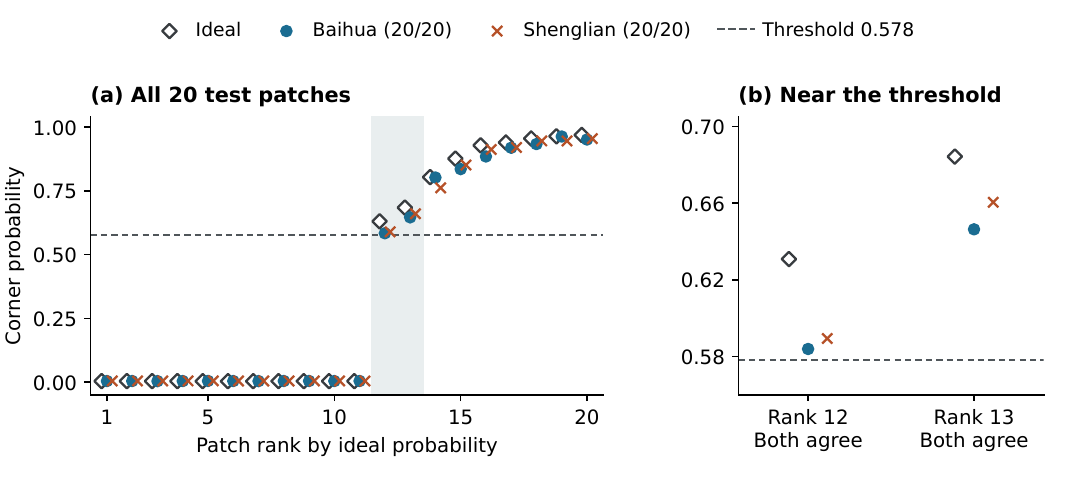}
\caption{Corner probabilities for the frozen classifier. (a) All 20 patches
in order of ideal probability. Symbols show the ideal score and each chip's
readout-corrected score; the dashed line is the decision threshold.
(b) The shaded ranks from (a), selected solely by proximity of their ideal
scores to the threshold, on an enlarged probability scale. The legend gives the fraction
of patches for which each chip and the noiseless simulation assigned the same class.}
\label{fig:hardware}
\end{figure}

Four basis-state preparations on each chip calibrated its readout before inference.
After readout correction, the mean absolute difference from the ideal corner probability was
0.01185 on Baihua and 0.01089 on Shenglian. At the validation-selected threshold of
0.57825, each processor assigned all 20 patches the same classes as noiseless simulation
(Figure~\ref{fig:hardware}). The closest case illustrates why different probabilities can
give the same classification: the simulated probability was 0.63087, compared with
0.58394 on Baihua and 0.58942 on Shenglian, all above threshold.

\section{Discussion and Conclusion}
We introduced and validated a general representation principle for few-qubit hybrid quantum learning:
placing the classical--quantum boundary at compact local positive-semidefinite (PSD) descriptors and
letting task symmetry govern whether scale (trace) and eigenbasis information are retained.
PSQR is defined for local PSD descriptors of any dimension. Beyond the two-qubit encoding of
$2\times2$ image structure tensors, we tested the same encoding rule in four-qubit simulations
on $3\times3$ point-cloud covariances and $4\times4$ multichannel signal matrices.
Entangling capability characterizes how much entanglement a circuit generates as its
parameters vary~\cite{sim2019entangling}. In PSQR, the entanglement of the prepared state
has a geometric meaning for each input: the Schmidt rank equals the rank of the nonzero PSD
descriptor, and for a positive-trace 2D structure tensor, squared concurrence equals
directional balance ($\eta = C^2$).

Experimentally and on hardware, this geometry-aligned design demonstrates three clear strengths.
First, among five parameter-matched (25-parameter) two-qubit architectures, energy-aware Schmidt-QPP
achieves the highest mean F1 on held-out corner patches (Table~\ref{tab:family}) and substantially
outperforms both the hand-crafted FAST detector and logistic regression in full-image detection
under Gaussian noise (Figure~\ref{fig:noise}(b)). Second, the contrasting behavior of spectral and
full PSQR across point clouds and multichannel signals directly confirms the practical value of
the symmetry-based encoding rule. Third, absorbing the final entangler into the Pauli
readout reduced inference to two CZ gates at depth six. On both Quafu processors, this
shallow circuit preserved the simulated classification of every patch in the 20-patch
test panel.

The present study focuses on single-frame local scoring, with feature extraction and training
performed classically; at the two-qubit scale, a parameter-matched classical MLP achieves
comparable F1 from the same geometric coordinates, and the standalone contribution of initial-state
entanglement remains to be isolated. Building on this foundation, a central direction for future
work is to rigorously establish---both theoretically and empirically---the conditions under which
this geometry-to-entanglement mapping yields a genuine algorithmic advantage, alongside jointly
benchmarking classical preprocessing, state preparation, circuit execution, and readout on real
low-light and multi-view sequences toward an end-to-end edge vision front-end.

\paragraph{Implementation.}
Training uses PyTorch differentiable statevectors, and PennyLane supports the
feature-matched re-uploading models~\cite{bergholm2018pennylane}.\footnote{We used OpenAI Codex for coding.}

\section*{Statements and Declarations}
\paragraph{Funding.} This work is supported by the National Natural Science Foundation of China (Grants 12475020
and 92565111), Quantum Science and Technology-National Science and Technology Major Project
(2021ZD0301701), and the National Key Research and Development Program of China
(2023YFC2205802).

\paragraph{Competing interests.} The authors declare no competing interests.

\paragraph{Data and code availability.} Model code, frozen corner benchmarks, scripts for replaying the Quafu measurements, and demonstrations are available at \url{https://github.com/Hronrad/PSQR}.

\setcounter{section}{0}\renewcommand{\thesection}{S\arabic{section}}\renewcommand{\theHsection}{supp.\arabic{section}}
\setcounter{table}{0}\renewcommand{\thetable}{S\arabic{table}}\renewcommand{\theHtable}{supp.\arabic{table}}
\setcounter{equation}{0}\renewcommand{\theequation}{S\arabic{equation}}\renewcommand{\theHequation}{supp.\arabic{equation}}
\setcounter{figure}{0}\renewcommand{\thefigure}{S\arabic{figure}}\renewcommand{\theHfigure}{supp.\arabic{figure}}
\section{Theoretical Appendix: Representation Identities}
Let $A\ne0$ be a Hermitian positive-semidefinite matrix, $S=\Tr A$, and $\rho_A=A/S$.
We use the convention $\vecop(X)=\sum_{ij}X_{ij}|i\rangle|j\rangle$.
The following arguments describe ideal encodings before any trainable gates.

\paragraph{Recovery and change of basis.}
Tracing out the second register contracts the column index:
\[
 \Tr_2\!\left(|X\rangle\!\rangle\langle\!\langle X|\right)
 =\sum_{ikj}X_{ij}X_{kj}^*|i\rangle\langle k|=XX^\dagger,
 \qquad |X\rangle\!\rangle=\vecop(X).
\]
For $X=\sqrt{\rho_A}$ this gives $\rho_A$ on the first register and $\rho_A^T$ on the second.
Writing $\rho_A=U\operatorname{diag}(\mu)U^\dagger$ gives the Schmidt expansion
$\sum_i\sqrt{\mu_i}|u_i\rangle|u_i^*\rangle$. Its Schmidt rank is $\operatorname{rank}A$.
Under $A\mapsto QAQ^\dagger$, uniqueness of the positive square root gives
$\sqrt{Q\rho_AQ^\dagger}=Q\sqrt{\rho_A}Q^\dagger$. Vectorization therefore acts on the state by
$Q\otimes Q^*$. The ordered eigenvalues do not change, so the spectral encoding is invariant.

\paragraph{Which directions can be discarded?}
Positive-scale invariance permits restriction to $\Tr A=1$. Two Hermitian matrices on that slice
are unitarily conjugate if and only if they share their ordered spectrum. A target invariant
under conjugation is thus a function of that spectrum. Conversely, spectral inputs cannot
separate two labels on the same orbit.

For binary $Y$, let $p_F=\mathbb E[Y\mid F]$ and $p_T=\mathbb E[Y\mid T]$, with
$F=(S,\rho_A)$ and $T=(S,\mu(A))$. Conditional expectation minimizes squared loss.
Since $T$ is determined by $F$, $p_F-p_T$ is $F$-measurable and
$\mathbb E[(Y-p_F)(p_F-p_T)]=0$. Squaring $Y-p_T=(Y-p_F)+(p_F-p_T)$ and taking expectations gives
\[
 R(T)-R(F)=\mathbb E[(p_F-p_T)^2].
\]
Both predictors know $S$. The gap is strictly positive exactly when $p_F\ne p_T$ on a set
of positive probability.

\paragraph{Corner geometry and its readout.}
Let $G$ have columns $\sqrt{w_p}g_p$. Then $M=GG^\mathsf T$ has rank equal to the dimension
of the span of the gradients with $w_p>0$. At $S>0$, the two-qubit state has amplitudes
$a=\sqrt{\lambda_1/S}$ and $b=\sqrt{\lambda_2/S}$ on $00$ and $11$. Its concurrence is
$C=2ab$~\cite{Wootters1998}. Thus $\det M=S^2C^2/4$, and subtracting $kS^2$ gives the Harris
response. Either local $Z$ measures $a^2-b^2$. The operator $XX$ exchanges the occupied
basis vectors, giving $2ab$; $YY$ gives $-2ab$ and $ZZ$ gives one.

\paragraph{Continuity at a rank change.}
Vectorization preserves the Frobenius norm. For positive-semidefinite $A,B$ with
$s_A=\Tr A\ge s_B=\Tr B\ge\tau>0$, the Powers--St{\o}rmer inequality~\cite{PowersStormer1970}
and the triangle inequality give
\[
 \big\||\Psi_A^{\rm full}\rangle-|\Psi_B^{\rm full}\rangle\big\|_2^2
 \le \|\rho_A-\rho_B\|_1
 \le \frac{\|A-B\|_1+|s_A-s_B|}{s_A}
 \le \frac{2\|A-B\|_1}{\tau}.
\]
Here $|s_A-s_B|\le\|A-B\|_1$. No smallest-eigenvalue bound is needed: the state remains
continuous at rank-deficient matrices of positive trace. The bound concerns the encoding,
not the classifier's threshold margin.

\end{document}